# Parallel dispersion-mapped optical computing at the optical I/O interface

Weijie Xu[1,3], Zhekai Zheng[2], Baoyuan Tang[1], Simin Li[2], Jijun He[2,*], Shilong Pan[2], and Junjia Wang[1,*]

*[1]School of Integrated Circuits, Southeast University, Nanjing, 210096, China*

*[2]National Key Laboratory of Microwave Photonics, Nanjing University of Aeronautics and Astronautics, Nanjing 210016, China.*

*[3]School of Electrical and Electronic Engineering, Nanyang Technological University, Singapore 639798, Singapore*

[*]Email: jijun.he@nuaa.edu.cn; junjia_wang@seu.edu.cn

## Abstract

Growing computational demands from artificial intelligence have motivated research on optical neural networks (ONNs) to overcome the speed and energy-efficiency bottlenecks of electronic processors. However, most on-chip ONN architectures rely heavily on planar waveguide routing and cascaded interference units, facing scalability and footprint constraints. Here, we introduce an ultra-compact, dispersion-mapped, parallel optical computing architecture operating directly at the optical I/O interface. A metamaterial grating antenna array maps wavelength-encoded soliton-microcomb signals onto far-field angular coordinates, performing passive optical convolution without planar waveguide cross-connections. We experimentally validate multimodal classification across visual (MNIST and CIFAR-10) and audio (vowel recognition) benchmarks, achieving accuracies of 94.8%, 86.1%, and 94.5%, respectively. The antenna-based convolution core occupies a footprint of 0.2 $mm^2$ and yields a device-level projected computational density of 45 TOPS/$mm^2$. This work establishes dispersion-mapped chip-to-free-space interconnects as a compact, scalable route toward parallel photonic convolution processors.

# Introduction

The explosive growth of artificial intelligence (AI), particularly the rise of large language models (LLMs) and generative AI, is driving an exponential surge in global demand for high-dimensional tensor computing[1-6]. Constrained by the von Neumann memory-wall bottleneck associated with data movement[7-11] and severe heat-dissipation challenges arising from CMOS scaling[12-14], modern electronic AI accelerators face fundamental limits in throughput and energy efficiency[15-18]. To address these bottlenecks, optical neural networks (ONNs) have emerged as a promising paradigm for analog linear computation[15, 19-23]. Unlike electronic processors that rely on charge transport for logic-gate operations, photonic computing harnesses photons as information carriers to execute computationally intensive matrix-vector multiplication (MVM) and linear tensor operations in the analog domain through passive linear optical transformations[24-28]. These properties motivate optical computing architectures aimed at improving computational density and energy efficiency[29-31].

Optical computing architectures leverage wavelength and spatial multiplexing to expand parallelism and computational density. Wavelength-division multiplexing (WDM) overcomes the bandwidth limitations of single-channel links by transmitting multiple independent optical carriers concurrently over a single physical medium, making it a compelling route to large-scale parallel photonic computing[32-35]. Conventional on-chip WDM schemes typically rely on discrete distributed-feedback (DFB) laser arrays, whose hardware complexity, wavelength stabilization, and multiplexing overhead scale unfavorably with channel count[36, 37]. By contrast, a soliton microcavity optical frequency comb (microcomb) generates numerous equidistant, broadband, and mutually coherent spectral lines from a single continuous-wave pump, offering a compact multi-wavelength light source for WDM systems[38-41]. However, efficiently translating this multi-wavelength capacity into high-density computation remains challenging. Most existing integrated convolutional and matrix processors still rely heavily on physical waveguide networks confined to a two-dimensional (2D) plane for signal routing and weight distribution[15, 42]. Coherent architectures based on Mach-Zehnder interferometer (MZI) meshes achieve high-precision MVM via singular value decomposition, yet their footprint scales quadratically ($O(N^2)$) with network dimension[43, 44]. This geometric expansion crowds the routing waveguides, exacerbating phase-error accumulation and cascaded insertion losses. Alternatively, microring resonator (MRR) arrays enable compact WDM weight banks[20, 45], but their resonant operation is susceptible to thermal crosstalk and typically requires active feedback control for wavelength locking, increasing system complexity and power overhead. Meanwhile, wavelength-routing architectures based on arrayed waveguide gratings (AWGs) natively support sliding-window convolution[46], yet remain restricted by dense planar waveguide crossings whose inter-channel crosstalk limits computational capacity as channel count grows. Conversely, free-space optical processors, such as spatial light modulators (SLMs) and three-dimensional (3D) diffractive optical neural networks (DONNs), offer extremely high spatial parallelism[21, 47], but suffer from bulky form factors and limited high-speed dynamic reconfigurability. Fundamentally, the optical I/O (OIO) interface bridging the photonic chip and the external optical domain governs overall system throughput and package footprint. Typical paradigms treat on-chip computing cores and OIO interfaces as separate physical modules, incurring extra coupling losses and large on-chip photodetector footprints while forcing all multidimensional waveguide routing and interference onto the chip plane, thereby restricting the scalability and computational density of microcomb-driven photonic processors.

Here, we introduce parallel optical computing directly at the OIO interface through an ultra-compact, dispersion-driven chip-to-free-space architecture based on a metamaterial grating antenna array. A soliton microcomb provides a broadband reservoir of wavelength carriers, from which 10 designated comb lines are independently amplitude-encoded, recombined, and injected into the customized metamaterial grating antenna array. The intrinsic dispersion of the grating antennas maps the wavelength-encoded data stream onto far-field steering-angle coordinates in free space, where multi-beam angular matching executes a passive sliding optical convolution directly at the OIO interface. We experimentally validate this architecture across visual (MNIST and CIFAR-10) and audio (vowel recognition) classification tasks, achieving accuracies of 94.8%, 86.1%, and 94.5%, respectively. With an ultra-compact convolution-core footprint of 0.2 $mm^2$ and a projected computational density of 45 $TOPS/mm^2$, this chip-to-free-space computing paradigm offers a scalable pathway toward compact, high-density optical AI processors.

# Results

## Working principle and mathematical mapping

Figure 1 illustrates the schematic of the optical computing system, which merges the high-throughput signal routing of integrated photonics with the high-dimensional parallelism of free-space optics. The architecture comprises a soliton microcomb source, an optical signal processor (OSP), a metamaterial grating antenna array, and a far-field infrared-camera detector. A narrow-linewidth continuous-wave laser pumps a silicon nitride (SiN) MRR to generate a single-soliton microcomb that serves as a broadband, scalable multi-wavelength carrier reservoir. By utilizing far-field optical-power integration, our architecture inherently relaxes the requirement for strict phase-locking among distinct wavelength channels, simplifying convolution while preserving the channel scalability of microcombs for high-channel-count implementations. Following residual-pump suppression, an optical filter (OF) selects 10 designated comb lines spanning 1500-1590 nm. A cyclic 16-channel AWG routes these carriers to 10 independently driven Mach-Zehnder-modulator (MZM) branches, with carrier ($\lambda_i$) assigned to $MZM_i$ ($i = 1,\ldots,10$). Each MZM encodes one sample-dependent input amplitude onto its assigned carrier. The 10 amplitude-encoded carriers are then recombined via a WDM combiner and injected into the customized metamaterial grating antenna array. The optical convolution core consists of three splitter-antenna kernel units, each with a nominal splitting ratio of [0.1, 0.5, 0.1]. Through grating dispersion, the antenna array diffracts the guided wavelength-encoded signals into well-defined far-field angles, physically realizing sliding $3 \times 1$ convolutional connectivity. Finally, the overlapping far-field beam intensities are recorded by the photodetector array of an infrared camera, enabling passive optical convolution directly at the OIO interface.

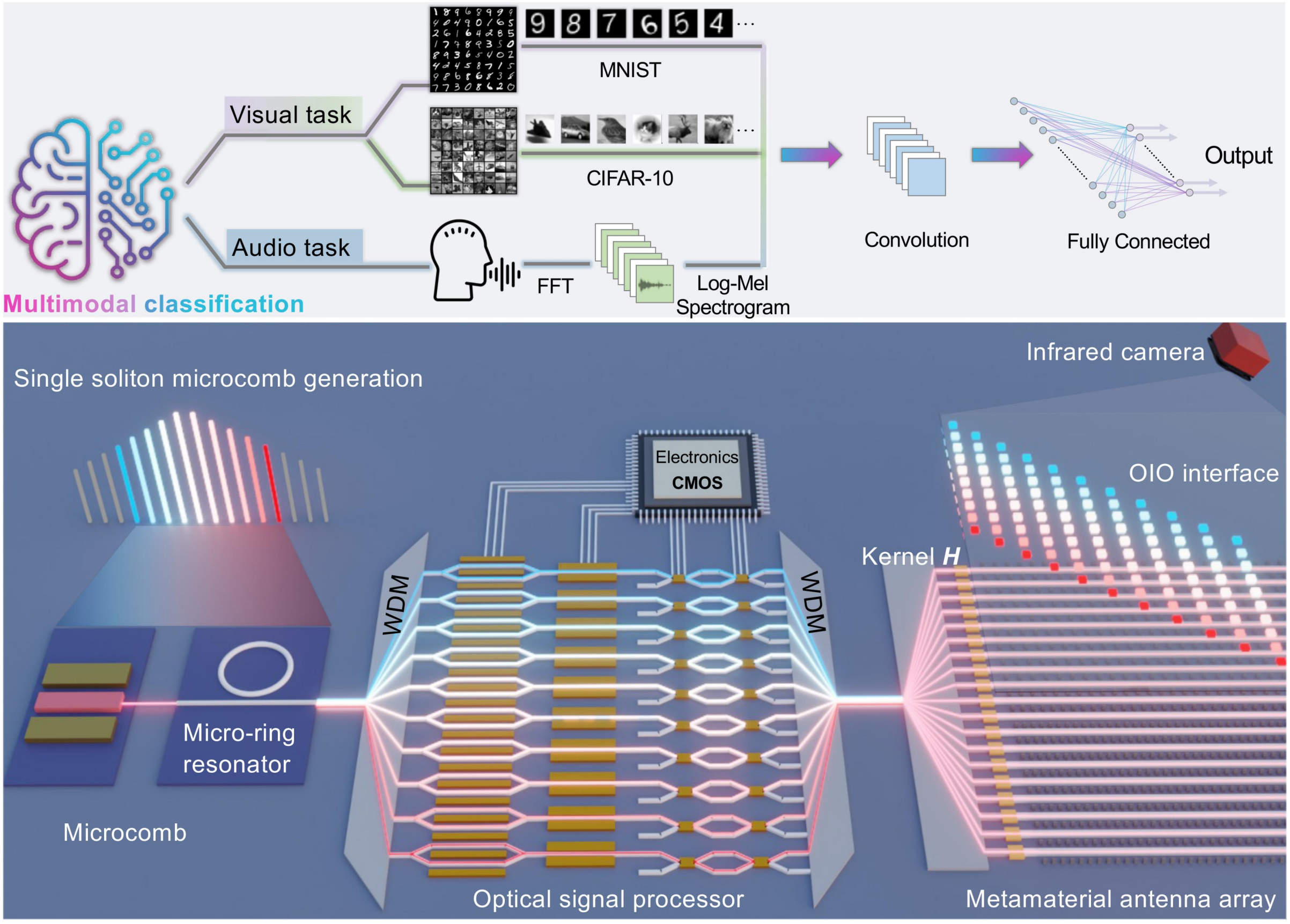

**Fig. 1. Schematic of an ultra-compact, dispersion-driven architecture for parallel optical computing at the OIO interface.** A broadband soliton microcomb is spectrally filtered by an OF to select 10 designated comb lines. A cyclic AWG routes the selected carriers to 10 independently driven MZM branches for wavelength-resolved amplitude encoding, after which the encoded carriers are recombined and injected into the metamaterial grating antenna array for passive far-field convolution.

Figure 2a details the chip-to-free-space multi-wavelength optical computing architecture (with optical micrographs of the core devices shown in Fig. 2b), which comprises three functional stages: multi-wavelength vector generation and multiplexing, optical weighting via the metamaterial grating antenna array, and free-space sliding multiply-accumulate (MAC) operations. Using nanoscale electron-beam lithography (EBL), the grating periods ($\Lambda_1$, $\Lambda_2$, and $\Lambda_3$) of the individual antenna channels are precisely defined. These periods govern the far-field radiation efficiency, beam-steering angles, and wavelength dispersion of the radiated beams, enabling optical signals from different channels to be routed and spatially overlapped in free space at predefined angles upon exiting the on-chip waveguides. Figure 2c illustrates the mathematical mapping between the physical optical domain and the electrical domain. A given 2D local feature matrix $X_{i,j}$ (for example, an $n \times n$ image of the handwritten digit “9”) is first resized and flattened into a one-dimensional (1D) input vector, which is then partitioned into short blocks matching the 10 available wavelength channels. During encoding, the $n$th element of each short vector is modulated onto carrier $\lambda_n$ by its assigned MZM ($n = 1, \ldots, 10$), and the modulated lines are recombined to form a wavelength-encoded optical input frame represented by $F_{w,a} = f(\lambda_n, a_n)$, where $a_n$ denotes the input amplitude and the corresponding encoded optical power at $\lambda_i$ is denoted by $S(\lambda_i)$. The three splitter-antenna kernel units implement a fixed $3 \times 1$ non-negative kernel bank. Once injected into the grating array, the weighted signals are steered by grating dispersion toward wavelength-dependent far-field deflection angles ($\theta$). By tailoring the period of each grating channel, the far-field deflection angles of adjacent channels at consecutive wavelengths are angularly matched. At each fixed angular coordinate at the OIO interface, the intensities of the spatially overlapping wavelength channels sum passively and are captured by the infrared camera, realizing the free-space convolution $\mathrm{Y}(\theta)=\sum_{\mathrm{i}=1}^{\mathrm{N}} \mathrm{S}(\lambda_{\mathrm{i}})\cdot \mathrm{H}(\lambda_{\mathrm{i}},\theta)$, where $H(\lambda_i,\theta)$ denotes the spatial transfer function of the metamaterial grating array. Following far-field detection and digitization, the extracted optical feature vector is fed into a trainable electronic multilayer classifier consisting of a hidden layer, a nonlinear activation function, and a task-specific output layer. In this manner, the architecture maps guided wavelength-intensity signals directly onto far-field angular coordinates at the OIO interface, enabling compact photonic convolution with high computational density.

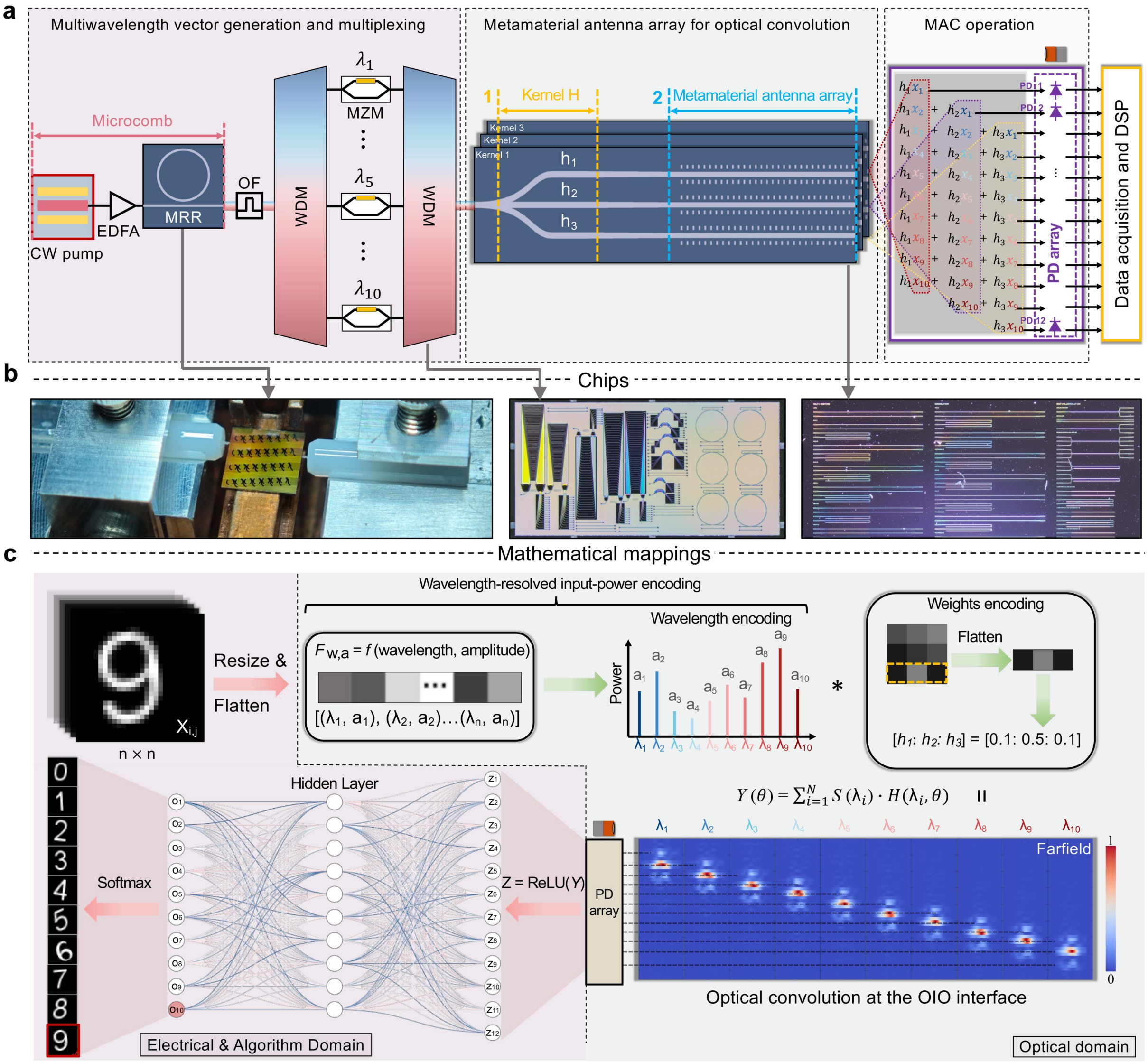

**Fig. 2. Chip-to-free-space optical computing architecture and mathematical mapping.** (a) Working principle of the optical convolution operation. (b) Optical micrographs of the SiN MRR, WDM multiplexer, and metamaterial grating antenna array. (c) Mathematical mapping of the dispersion-driven convolution operation.

## Single-soliton microcomb generation

For the experimental implementation, we fabricated and characterized a single-soliton microcavity optical frequency comb. A narrow-linewidth continuous-wave laser (TOPTICA

CTL1550) centered at 1551.9 nm is amplified to 28 dBm by an erbium-doped fiber amplifier (EDFA, CONNET MFAS-EY-C-B), followed by an optical narrow bandpass filter (BPF) to suppress the amplified spontaneous emission (ASE) noise. The purified pump light is then efficiently coupled into the silicon nitride (SiN) microresonator via a lensed fiber[48]. Throughout the measurements, the chip temperature is strictly stabilized at $22 \pm 0.1$ °C using a thermoelectric cooler (TEC). We employed a scheme combining forward laser frequency scanning with backward tuning to successfully access the stable single-soliton state[49]. After filtering out the strong residual pump component with a tunable fiber Bragg grating (FBG), the output spectrum was recorded using an optical spectrum analyzer (YOKOGAWA AQ6375E). As depicted in Fig. 3a, the generated single-soliton microcomb spans over 100 nm with a 3-dB bandwidth of approximately 60 nm. This excellent broadband performance is largely attributed to the precise characterization of the anomalous dispersion using our custom-built optical vector analysis (OVA) system[50], which significantly enhanced the dispersion engineering and optimization of the SiN microresonator across multiple fabrication iterations.

## Performance characterization of the metamaterial grating antenna array

The metamaterial grating antenna array connects the on-chip optical path and OIO interface, serving as the core engine for free-space convolution operations. Figure 3b shows the simulated electric-field distribution of a representative weighted splitter designed to achieve a splitting ratio of $[h_1:h_2:h_3] \approx [0.1:0.5:0.1]$ for the $3 \times 1$ sliding convolution operation. The top view of the three-channel metamaterial grating antenna array is shown in Fig. 3c. A detailed description of the individual ridge-waveguide grating antenna can be found in our previous work[51]. Here, the three antenna channels employ grating periods of $\Lambda_1 = 0.685$ μm, $\Lambda_2 = 0.670$ μm, and $\Lambda_3 = 0.660$ μm. Figure 3d shows the simulated radiation efficiencies of the individual antenna channels and the composite three-channel array across 1500-1600 nm, confirming stable, high-efficiency far-field radiation (> 60%) over this entire band. Figure 3e illustrates the simulated far-field wavelength tunability of the metamaterial grating antenna. As the input wavelength is continuously scanned from 1500 nm to 1590 nm, the beam-steering angle $\theta$ shifts monotonically and approximately linearly. This deterministic wavelength-to-angle mapping enables multiple beams from different channels to be angularly matched at target far-field coordinates by tuning the individual grating periods ($\Lambda$), confirming that the intrinsic dispersion of metamaterial gratings can replace complex 2D planar waveguide routing.

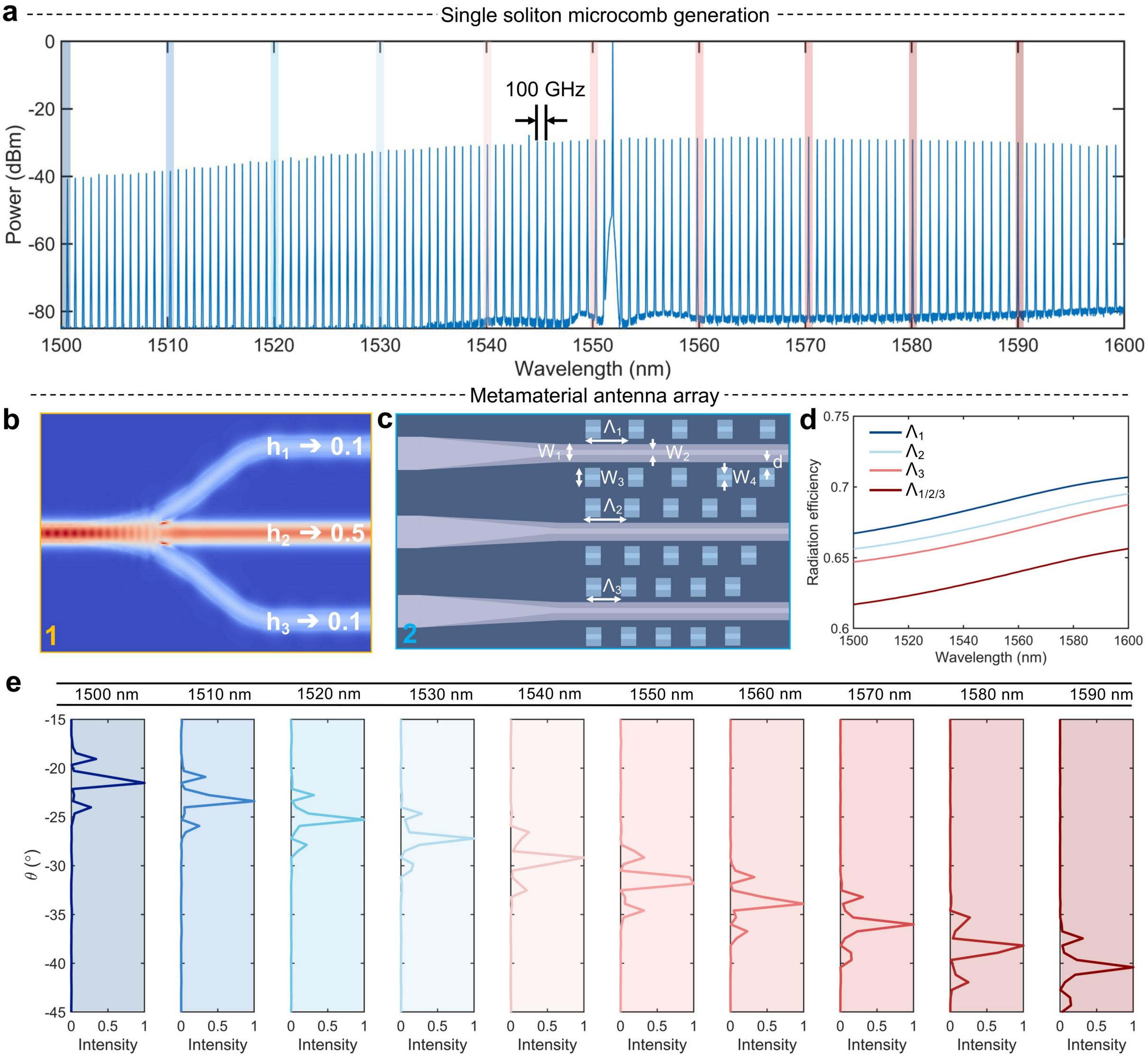

**Fig. 3. Performance characterization of the single-soliton microcomb and metamaterial grating antenna array.** (a) Optical spectrum of the generated Kerr frequency comb. (b) Simulated electric field distribution of a weighted splitter, corresponding to $[h_1:h_2:h_3] = [0.1:0.5:0.1]$. (c) Top view of the metamaterial grating antenna array. (d) Simulated radiation efficiencies of the individual antenna channels

with grating periods $\Lambda_1$, $\Lambda_2$, and $\Lambda_3$ and of the complete three-channel antenna array over 1500-1600 nm. (e) Simulated far-field radiation profiles along the $\theta$ direction as the input wavelength sweeps from 1500 to 1590 nm.

## Experimental validation of optical convolution

To validate the optical convolution mechanism, we first characterized a representative $3 \times 1$ splitter-antenna kernel unit ($m = 1$). Figure 4a shows the measured normalized channel transmissions across 1500-1590 nm, corresponding to the wavelength-dependent physical power-transfer coefficients $h_{1,1}(\lambda_i)$, $h_{1,2}(\lambda_i)$, and $h_{1,3}(\lambda_i)$ of its three output ports. The inset shows an SEM image of a three-channel metamaterial antenna array. The central channel remains the dominant contribution across all the selected operating wavelengths, consistent with the intended non-negative $3 \times 1$ weighting operation. For kernel unit $m$ ($m = 1, 2, 3$), wavelength $\lambda_i$, and output port $j$ ($j = 1, 2, 3$), $h_{m,j}(\lambda_i)$ denotes the effective linear transfer coefficient, forming the kernel vector $H_m(\lambda_i) = [h_{m,1}(\lambda_i), h_{m,2}(\lambda_i), h_{m,3}(\lambda_i)]^{\mathrm{T}}$. Owing to fabrication deviations, $H_m(\lambda_i)$ varies across the operating wavelengths. The measured $H_m(\lambda_i)$ was used in all subsequent calculations. Complete wavelength-dependent physical kernel coefficients for all three units are provided in Supplementary Note S3. Following the optical-domain multiplication of the input features and weights, the MAC operations and the sliding of the kernels are performed passively via the far-field beam steering of the grating antenna array. Figure 4b shows the measured far-field steering angles of the three-channel metamaterial grating antenna array across 10 sampled wavelengths. Because the complete set of 12 output positions spans an angular range of approximately 22°, which exceeds the field of view of the infrared-camera system, the far-field intensities were acquired sequentially. For a 10-element wavelength-encoded input block and a $3 \times 1$ kernel, the optical convolution produces 12 output positions. The labels 1-12 therefore represent the short-vector convolution outputs used as the elementary building blocks for the long-vector convolution procedure described below. The sliding of the convolution kernel window is represented by the shift of the multi-beam far-field angles with wavelength. Figure 4c shows the measured far-field intensity of single-channel and three-channel grating antenna arrays with different periods, captured by an infrared camera. The beams are all collimated in the $\theta$ direction, consistent with the simulation, demonstrating desirable far-field radiation qualities. In this proof-of-concept, we utilize camera-based measurements to characterize the static far-field optical transfer functions and extract optical features for subsequent offline processing, providing a foundational validation for the spatial convolution mapping at the OIO interface. To assess convolution fidelity, we encoded a Gaussian-shaped input vector onto the 10 wavelength channels $\lambda_i$ (Fig. 4d) and recorded the far-field outputs of a representative splitter-antenna unit using the infrared camera. Figure 4e compares the experimental measurements (red) against numerical predictions computed with $H_1(\lambda_i)$ (blue), showing close agreement. We further quantified the impact of kernel dispersion by comparing numerical outputs calculated using the measured $H_1(\lambda_i)$ with those obtained from the nominal kernel $[0.1, 0.5, 0.1]^{\mathrm{T}}$ across 1000 random input vectors (with entries in [0, 1], each yielding 12 outputs). From the resulting deviation distribution (Fig. 4f), a standard deviation of $\sigma = 0.0558$ over the nominal output range of 0-0.7 corresponds to a model-based equivalent bit resolution of $\approx 3.6$ bits.

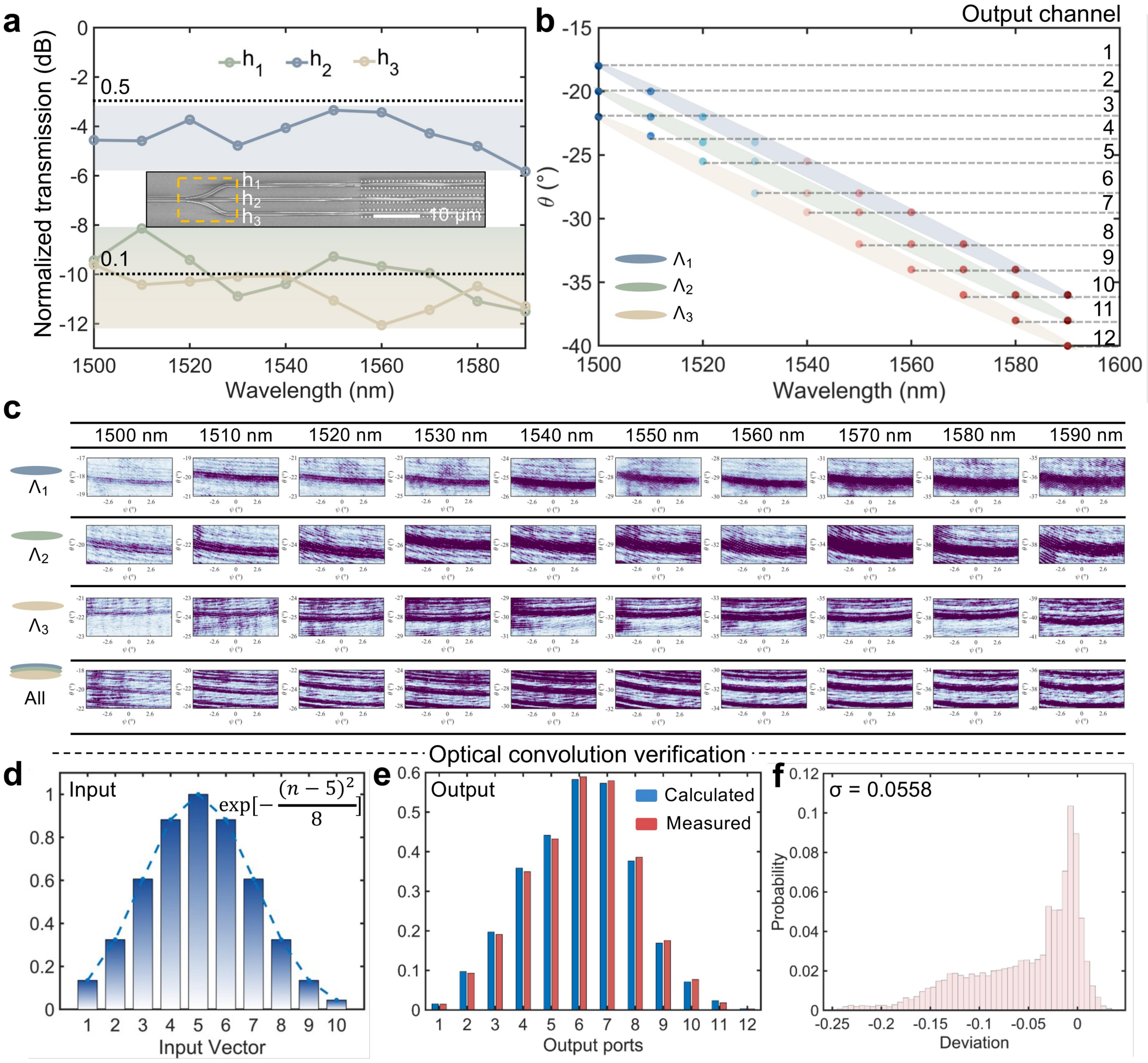

**Fig. 4**. **Experimental validation of convolution operations in chip-to-free-space optical computing.** (a) Measured normalized transmission spectra of a representative weighted splitter over a broad wavelength range (1500-1590 nm). The inset shows an SEM image of the metamaterial grating antenna array. (b) Measured far-field peak angles of the three-channel array from 1500 to 1590 nm, forming 12 output channels. (c) Measured far-field intensity images of individual single-channel beams ($\Lambda_1$, $\Lambda_2$, and $\Lambda_3$) and the combined three-channel output. (d) Gaussian-shaped input vector encoded across the 10 wavelength channels. (e) Comparison of calculated (blue) and experimentally measured (red) optical convolution outputs. (f) Histogram of numerical output deviations between the measured-kernel and nominal-kernel models.

Next, we evaluated system-level performance on real-world multimodal AI classification benchmarks using the experimental setup illustrated in Fig. 5a. As detailed previously, ten selected lines from the generated single-soliton microcomb were amplitude-encoded by the OSP and injected into the metamaterial grating antenna array for passive optical convolution. The resulting far-field optical features were captured by the infrared camera and fed into electronic fully connected neural network layers for final classification. In Fig. 5b, we used a hybrid optical-electronic convolutional neural network for 10-class handwritten-digit classification. The optical front end comprises three splitter-antenna kernel units, each implementing a fixed $3 \times 1$ kernel with a nominal weight profile of [0.1, 0.5, 0.1]. Each input image was resized and flattened into a $144 \times 1$ vector. Full 1D optical convolution with each fixed $3 \times 1$ kernel produced a $146 \times 1$ feature map, and the three sequentially acquired branch outputs were concatenated into a $438 \times 1$ optical feature vector. After digitization, a two-layer electronic classifier processed this vector: a 10-neuron fully connected hidden layer with ReLU activation, followed by a 10-neuron output layer with softmax normalization. Only the electronic classifier weights were trained offline via stochastic gradient descent to minimize cross-entropy loss, while the optical kernels remained fixed (Supplementary Note S4). As shown in the confusion matrix in Fig. 5e, this convolutional network achieves an experimental classification accuracy of 94.8%. We further evaluated the visual processing capability on the more complex CIFAR-10 dataset (Fig. 5c). The natural object images were converted into grayscale, resized, and flattened into $1024 \times 1$ input vectors. Full one-dimensional optical convolution with each fixed $3 \times 1$ kernel produced a $1026 \times 1$ feature map, and the 3 branch-specific outputs were concatenated into a $3078 \times 1$ measured optical feature vector. To capture richer spatial features of natural objects, the electronic classifier used a first fully connected hidden layer with 128 neurons followed by ReLU activation, then a second fully connected layer with 10 output neurons and Softmax normalization. As shown in Fig. 5f, the system achieves an experimental classification accuracy of 86.1% across the ten object categories. To demonstrate multimodal versatility, we also performed vowel recognition (Fig. 5d). Each time-domain audio waveform was transformed into the frequency domain via a fast

Fourier transform (FFT) to compute its log-Mel spectrogram, which was cropped, feature-extracted, and flattened into a $144 \times 1$ input vector for processing by the same three optical kernel units. The resulting optical feature vector was classified by an electronic network comprising a 10-neuron hidden layer (ReLU) and a 5-neuron output layer (softmax), yielding an experimental accuracy of 94.5% (Fig. 5g). The difference between the measured results and the theoretical calculation arises from actual hardware thermal noise, fabrication imperfections, and optical path perturbations during the experiment. Collectively, these three benchmarks demonstrate that the same fixed optical kernel bank effectively supports diverse visual and audio inputs. The three-kernel implementation establishes a spatially replicated fixed-kernel bank. It inherently supports concurrent operation, offering a direct and highly parallel scaling pathway for the optical convolution core in fully integrated optoelectronic architectures.

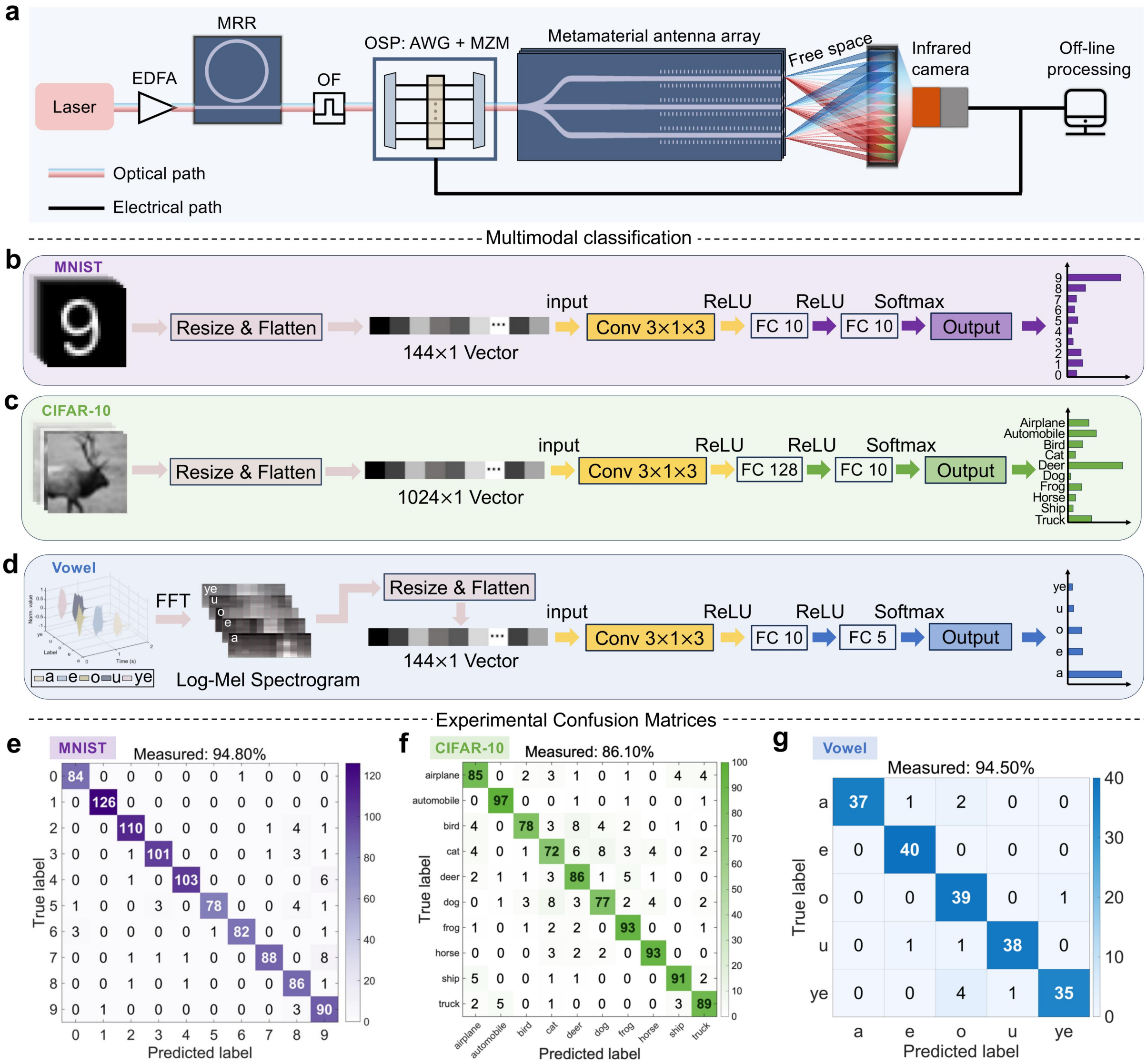

**Fig. 5. System-level experimental demonstrations of multimodal AI classification.** (a) Schematic of the experimental setup, including microcomb generation, the OSP, the metamaterial grating antenna arrays, far-field detection, and offline processing. (b-d) Network structures for the MNIST (b), CIFAR-10 (c), and vowel recognition (d) tasks, where the yellow blocks denote the optically implemented fixed convolutional kernel bank. (e-g) Measured confusion matrices for the MNIST (e), CIFAR-10 (f), and vowel (g) classification tasks.

## Discussion and Outlook

Beyond 1D kernels, the proposed architecture readily extends to 2D convolution, as demonstrated by our analytical and numerical design study of a four-channel grating antenna array. As shown in Fig. 6a, a standard $2 \times 2$ convolution operation can be spatially decomposed and mapped onto a four-channel metamaterial grating antenna array. Specifically, the 2D kernel is flattened into a 1D physical array of four weighted channels (weights $h_1$, $h_2$, $h_3$, and $h_4$) with distinct grating periods ($\Lambda_1$ = 0.65 μm, $\Lambda_2$ = 0.66 μm, $\Lambda_3$ = 0.695 μm, and $\Lambda_4$ = 0.705 μm) to steer four beams into the far field. Through dispersion matching, the wavelength-encoded beams overlap at targeted far-field coordinates, directly yielding the 2D convolution outputs ($y_1$, $y_2$, $y_3$, and $y_4$). These theoretical and numerical results indicate that larger convolution kernels can be supported simply by expanding the channel count of the grating antenna array.

The theoretical upper bound on the parallel channel capacity of this architecture is governed by underlying physical dispersion and diffraction limits. In free space, the maximum number of parallel optical channels is primarily determined by three parameters: single-beam divergence, antenna wavelength sensitivity, and the angular separation between adjacent far-field beams. Specifically, Fig. 6b-I shows the measured single-beam far-field profiles at 1550 nm, exhibiting an angular full width at half maximum (FWHM) of approximately 0.318-0.335°. Figure 6b-II summarizes the measured wavelength-dependent steering angles, yielding a wavelength sensitivity of $|d\theta/d\lambda| \approx 0.21$ °/nm. The angular separation ($\Delta\theta$) between adjacent far-field beams is set by the grating periods of the antenna channels and measures approximately 2-2.1° for the selected period set, as identified from representative equal-power, unweighted far-field profiles at 1540, 1550, and 1560 nm (Fig. 6b-III). To align the beam from one channel at wavelength $\lambda_1$ with that of an adjacent channel at the next wavelength $\lambda_2$, the required wavelength spacing is $\Delta\theta/|\mathrm{d}\theta/\mathrm{d}\lambda|$. Consequently, for an available optical bandwidth $\Delta\lambda$, the maximum number of parallel channels ($N_{\text{channel}}$) is given by

$$\mathrm{N}_{channel} = \frac{\Delta\lambda}{\Delta\theta} \times \left|\frac{d\theta}{d\lambda}\right| \tag{1}$$

Notably, the angular separation $\Delta\theta$ between adjacent channels must be at least twice the single-beam divergence to prevent spatial aliasing. Accordingly, future implementations can scale to substantially higher channel counts by leveraging ultra-wideband microcombs, tailoring grating periods to reduce angular separation, or adopting photonic-crystal metamaterials with stronger angular dispersion. As the channel count grows, a microcomb provides a frequency-ordered carrier set from a single pump laser, avoiding the need for a dedicated laser per channel.

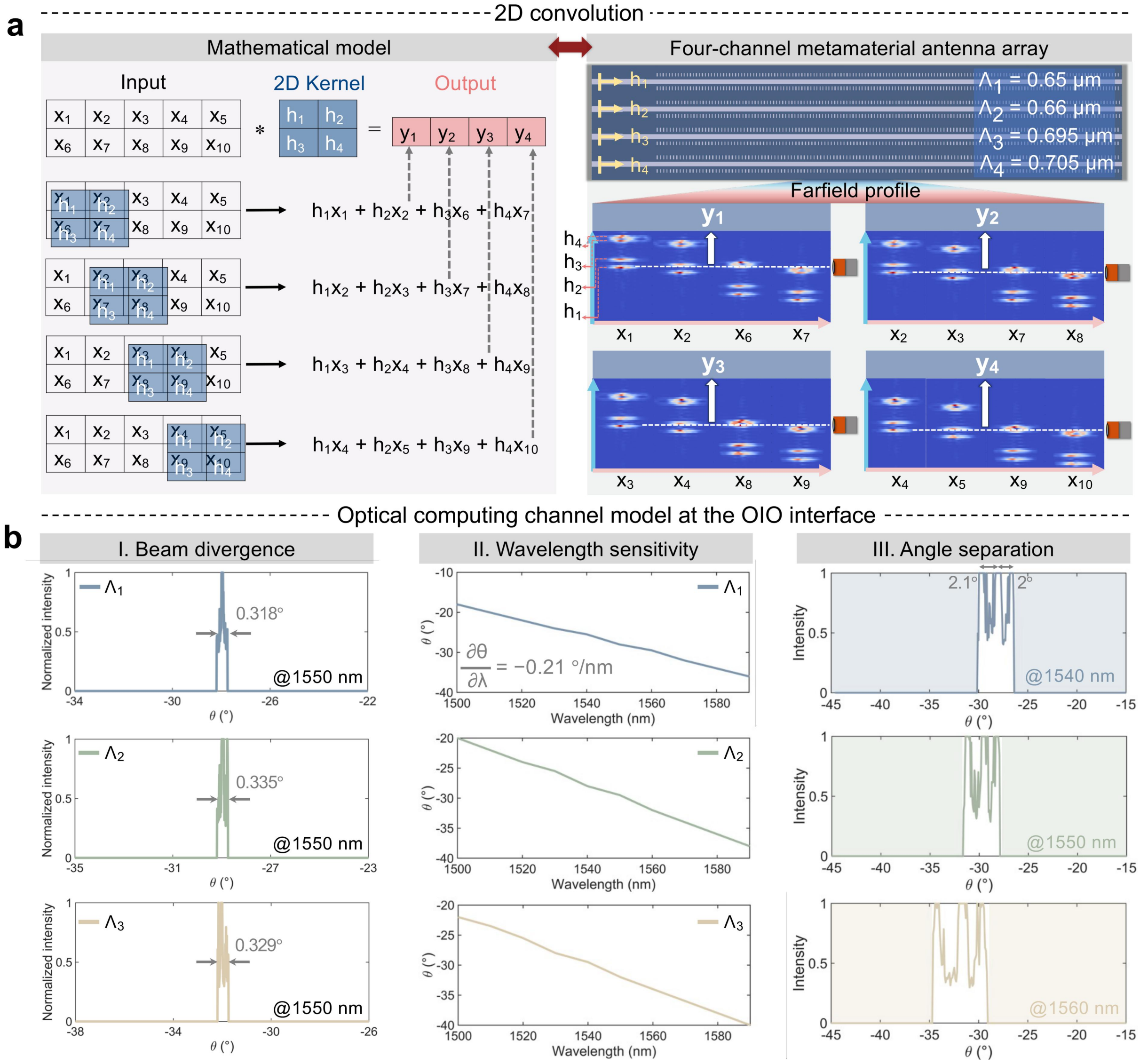

**Fig. 6. Extension to 2D convolution and theoretical channel-capacity limit.** (a) Mathematical model and four-channel metamaterial grating antenna mapping for $2 \times 2$ convolution. (b) Experimental evaluation of the optical computing channel limit, constrained by three parameters: (I) beam divergence, (II) wavelength sensitivity, and (III) angle separation.

In summary, we propose and experimentally demonstrate an ultra-compact, scalable, dispersion-driven optical computing architecture at the OIO interface. By harnessing the intrinsic wavelength-angle dispersion of metamaterial grating antenna arrays, the system maps parallel microcomb-encoded data streams onto far-field steering-angle coordinates, executing passive optical convolution without planar waveguide routing. The convolution core occupies a 0.2 $mm^2$ footprint with a projected computational density of 45 TOPS/$mm^2$, and the hybrid system achieves experimental classification accuracies of 94.8% on MNIST, 86.1% on CIFAR-10, and 94.5% on vowel recognition. These results establish dispersion-mapped metamaterial grating interconnects as a promising foundation for compact, high-density optical AI accelerators.

## Methods

### Device simulation

The three-dimensional finite-difference time-domain (3D-FDTD) method is used to perform the physical simulation of the metamaterial grating antenna array, weighted splitter, SiN MRR, AWG, and optical MZI. The grating period of the metamaterial antenna array is designed using the particle swarm optimization (PSO) algorithm to ensure a mapping between the input wavelength (1500-1590 nm) and the far-field steering angle. The finite element method (FEM) is applied to calculate the distribution of optical waveguide modes. The fabrication process and structural parameters of the splitter-antenna core are provided in Supplementary Note S2.

### Projected computational density

To evaluate the scaling potential of the architecture, we estimated the projected computational density of the splitter-antenna convolution core. For 10 selected wavelength carriers spanning 1500–1590 nm, the projected core computational density reaches 45 TOPS/$mm^2$ according to:

$$\frac{2 \times M \times C \times N_{\lambda} \times 50\,\mathrm{GHz}}{0.2\,\mathrm{mm}^2} = 45\,\mathrm{TOPS/\,mm}^2 \tag{2}$$

Here, $M = 3$ is the number of physical optical kernel units assumed to operate concurrently in the projected configuration. $C = 3$ is the number of weighting channels per kernel. $N_{\lambda} = 10$ is the number of wavelength channels used in the calculation. Given the ~100 GHz channel spacing of the AWG, a maximum input-vector modulation rate of 50 GHz is supported by high-speed thin-film lithium-niobate MZMs. 0.2 $mm^2$ is the footprint of the metamaterial antenna arrays (see Supplementary Note S1). This value excludes the microcomb, optical signal processor, fiber coupling, free-space propagation, camera detector, and offline processing. Table S2 compares the routing requirements and computational densities of representative optical computing architectures (see Supplementary Note S6).

## Precision evaluation

Numerical convolution outputs computed with the experimentally measured kernel $H_1(\lambda_i)$ were compared against those computed with the nominal kernel $[0.1, 0.5, 0.1]^{\mathrm{T}}$. The output deviation was defined as $e = y_{\mathrm{meas}} - y_{\mathrm{nom}}$, and its sample standard deviation $\sigma$ was evaluated across all 12 outputs of 1000 random input vectors. The model-based equivalent resolution was then calculated as $N_b = \log_2(A_{\mathrm{FS}} / \sigma)$, where $A_{\mathrm{FS}} = 0.7$ denotes the full-scale nominal output range under identical normalization.

## Experimental setup

The system-level experimental demonstration comprised single-soliton microcomb generation, comb-line selection, wavelength-resolved amplitude encoding, WDM recombination, and metamaterial-antenna convolution. A narrow-linewidth continuous-wave laser was amplified by an erbium-doped fiber amplifier (EDFA) and passed through a narrow bandpass filter (BPF) to suppress amplified spontaneous-emission noise before pumping a high-Q SiN MRR. The MRR generated a stable single-soliton microcomb. After residual-pump suppression using a tunable fiber Bragg grating (FBG), an OF then selected 10 designated comb lines for the experiment. The selected carriers were routed by a cyclic 16-channel AWG to 10 independently driven Mach-Zehnder-modulator branches, with carrier ($\lambda_i$) assigned to $MZM_i$. Each MZM encoded the corresponding sample-dependent input value. The amplitude-encoded carriers were recombined through a WDM combiner, injected into the metamaterial antenna array, and diffracted into free space. An infrared camera recorded the far-field spots at successive angular positions (Supplementary Note S5).

## Acknowledgements

We acknowledge funding from the National Natural Science Foundation of China (62375051 and 62571238), the Leading-Edge Technology Program of the Jiangsu Natural Science Foundation (BK20232001, BF2026023), and the Jiangsu Double Innovation Team Program (JSSCTD20250044).

## Data availability

Data underlying the results presented in this paper are not publicly available at this time but may be obtained from the authors upon reasonable request.

## Conflict of interest

The authors declare no competing interests.

## Author contributions

W.X. and J.W. conceived the concept. W.X. and B.T. designed the photonic devices and performed the numerical simulations. Z.Z. designed the microcomb chip. W.X., Z.Z., and B.T. conducted the experiments and analyzed the data. W.X. and Z.Z. drafted the manuscript. S.L., J.H., S.P., and J.W. supervised the project. All authors discussed the results, reviewed the manuscript, and approved the final version.

# References

1 LeCun, Y., Bengio, Y. & Hinton, G. Deep learning. *Nature* **521**, 436-444 (2015).

2 Ghahramani, Z. Probabilistic machine learning and artificial intelligence. *Nature* **521**, 452-459 (2015).

3 Wang, H. *et al.* Scientific discovery in the age of artificial intelligence. *Nature* **620**, 47-60 (2023).

4 Yuksekgonul, M. *et al.* Optimizing generative AI by backpropagating language model feedback. *Nature* **639**, 609-616 (2025).

5 Chen, S., Li, Y., Wang, Y., Chen, H. & Ozcan, A. Optical generative models. *Nature* **644**, 903-911 (2025).

6 Ahmed, S. R. *et al.* Universal photonic artificial intelligence acceleration. *Nature* **640**, 368-374 (2025).

7 Horowitz, M. 1.1 computing's energy problem (and what we can do about it). In *2014 IEEE international solid-state circuits conference digest of technical papers (ISSCC)*, 10-14 (2014).

8 Zou, X., Xu, S., Chen, X., Yan, L. & Han, Y. Breaking the von Neumann bottleneck: architecture-level processing-in-memory technology. *Sci. China. Inf. Sci.* **64**, 160404 (2021).

9 Migliato Marega, G. *et al.* Logic-in-memory based on an atomically thin semiconductor. *Nature* **587**, 72-77 (2020).

10 Wang, S. *et al.* Two-dimensional ferroelectric channel transistors integrating ultra-fast memory and neural computing. *Nat. Commun.* **12**, 53 (2021).

11 Xu, X. *et al.* 11 TOPS photonic convolutional accelerator for optical neural networks. *Nature* **589**, 44-51 (2021).

12 Markov, I. L. Limits on fundamental limits to computation. *Nature* **512**, 147-154 (2014).

13 Pauka, S. J. *et al.* A cryogenic CMOS chip for generating control signals for multiple qubits. *Nat. Electron.* **4**, 64-70 (2021).

14 Fang, Z. *et al.* Ultra-low-energy programmable non-volatile silicon photonics based on phase-change materials with graphene heaters. *Nat. Nanotechnol.* **17**, 842-848 (2022).

15 Wetzstein, G. *et al.* Inference in artificial intelligence with deep optics and photonics. *Nature* **588**, 39-47 (2020).

16 Shastri, B. J. *et al.* Photonics for artificial intelligence and neuromorphic computing. *Nat. Photonics* **15**, 102-114 (2021).

17 Feldmann, J. *et al.* Parallel convolutional processing using an integrated photonic tensor core. *Nature* **589**, 52-58 (2021).

18 Sebastian, A., Le Gallo, M., Khaddam-Aljameh, R. & Eleftheriou, E. Memory devices and applications for in-memory computing. *Nat. Nanotechnol.* **15**, 529-544 (2020).

19 Shen, Y. *et al.* Deep learning with coherent nanophotonic circuits. *Nat. Photonics* **11**, 441-446 (2017).

20 Ashtiani, F., Geers, A. J. & Aflatouni, F. An on-chip photonic deep neural network for image classification. *Nature* **606**, 501-506 (2022).

21 Lin, X. *et al.* All-optical machine learning using diffractive deep neural networks. *Science* **361**, 1004-1008 (2018).

22 Fu, T. *et al.* Optical neural networks: progress and challenges. *Light Sci. Appl.* **13**, 263 (2024).

23 Pai, S. *et al.* Experimentally realized in situ backpropagation for deep learning in photonic neural networks. *Science* **380**, 398-404 (2023).

24 Zhou, H. & Dong, J. Prospects of photonic computing for artificial intelligence. *Natl. Sci. Rev.* nwag089 (2026).

25 Feng, C. *et al.* Integrated multi-operand optical neurons for scalable and hardware-efficient deep learning. *Nanophotonics* **13**, 2193-2206 (2024).

26 Song, Y. *et al.* Integrated electro-optic digital-to-analogue link for efficient computing and arbitrary waveform generation. *Nat. Photonics* **19**, 1107-1115 (2025).

27 Cong, G. & Namiki, S. Photonic Neural Networks: Principles, Progress, and Prospects Toward Streaming Processes. *J. Lightwave Technol.* **44**, 821-844 (2026).

28 Brückerhoff-Plückelmann, F. *et al.* A large scale photonic matrix processor enabled by charge accumulation. *Nanophotonics* **12**, 819-825 (2023).

29 Xu, Z. *et al.* Large-scale photonic chiplet Taichi empowers 160-TOPS/W artificial general intelligence. *Science* **384**, 202-209 (2024).

30 Zhu, Y. *et al.* LightIN: a versatile silicon-integrated photonic field programmable gate array with an intelligent configuration framework for next-generation AI clusters. *Light Sci. Appl.* **15**, 165 (2026).

31 Farmakidis, N., Dong, B. & Bhaskaran, H. Integrated photonic neuromorphic computing: opportunities and challenges. *Nat. Rev. Electr. Eng.* **1**, 358-373 (2024).

32 Miscuglio, M. & Sorger, V. J. Photonic tensor cores for machine learning. *Appl. Phys. Rev.* **7**, 031404 (2020).

33 Sludds, A. *et al.* Delocalized photonic deep learning on the internet’s edge. *Science* **378**, 270-276 (2022).

34 Feng, C. *et al.* Toward high-speed and energy-efficient computing: a WDM-based scalable on-chip silicon integrated optical comparator. *Laser Photonics Rev.* **15**, 2000275 (2021).

35 Yin, R. *et al.* Integrated WDM-compatible optical mode division multiplexing neural network accelerator. *Optica* **10**, 1709 (2023).

36 Shu, H. *et al.* Microcomb-driven silicon photonic systems. *Nature* **605**, 457-463 (2022).

37 Corcoran, B. *et al.* Ultra-dense optical data transmission over standard fibre with a single chip source. *Nat. Commun.* **11**, 2568 (2020).

38 Chang, L., Liu, S. & Bowers, J. E. Integrated optical frequency comb technologies. *Nat. Photonics* **16**, 95-108 (2022).

39 Wang, J. *et al.* Microcomb-enabled parallel self- calibration optical convolution streaming processor. *Light Sci. Appl.* **15**, 149 (2026).

40 Song, X. *et al.* Full dimensional control of structured microwaves based on microcombs. *Nat. Photonics* **20**, 377-385 (2026).

41 Pan, Z. *et al.* Large-scale integrated optoelectronic chaos for machine learning acceleration. *Nat. Commun.*, doi:10.1038/s41467-026-73440-2 (2026).

42 Liao, K., Dai, T., Yan, Q., Hu, X. & Gong, Q. Integrated Photonic Neural Networks: Opportunities and Challenges. *ACS Photonics* **10**, 2001-2010 (2023).

43 Clements, W. R., Humphreys, P. C., Metcalf, B. J., Kolthammer, W. S. & Walmsley, I. A. Optimal design for universal multiport interferometers. *Optica* **3**, 1460-1465 (2016).

44 Pérez, D. *et al.* Multipurpose silicon photonics signal processor core. *Nat. Commun.* **8**, 636 (2017).

45 Tait, A. N. *et al.* Neuromorphic photonic networks using silicon photonic weight banks. *Sci. Rep.* **7**, 7430 (2017).

46 Zhang, S. *et al.* Photonic edge intelligence chip for multi-modal sensing, inference and learning. *Nat. Commun.* **16**, 10136 (2025).

47 Bueno, J. *et al.* Reinforcement learning in a large-scale photonic recurrent neural network. *Optica* **5**, 756-760 (2018).

48 Chen, D. *et al.* Light coupling to photonic integrated circuits using optimized lensed fibers. *Phys. Rev. Appl.* **25**, 014078 (2026).

49 Guo, H. *et al.* Universal dynamics and deterministic switching of dissipative Kerr solitons in optical microresonators. *Nat. Phys.* **13**, 94-102 (2017).

50 Yang, H. *et al.* 5.2-THz-bandwidth miniaturized spectrometer using a GHz-tunable laser. *PhotoniX* **6**, 32 (2025).

51 Xu, W. *et al.* High Sensitivity and Large Scanning Range Optical Antennas Enabled by Multicasting Ridge-Waveguide Subwavelength Structure Arrays. *ACS Photonics* **12**, 5068-5073 (2025).